\documentclass[conference]{IEEEtran}
\IEEEoverridecommandlockouts

\usepackage{cite}
\usepackage{amsmath,amssymb,amsfonts}
\usepackage{fancyvrb}
\usepackage{graphicx}
\usepackage{tikz}
\usetikzlibrary{arrows.meta, positioning, fit, backgrounds, shapes.multipart}
\usepackage{hyperref}
\usepackage{subcaption}

\begin{document}

\title{Badgers: Generating Bad Data from Causal Graphs to Test Data-Driven Software}

\author{
  \IEEEauthorblockN{Julien Siebert}
  \IEEEauthorblockA{
     \textit{Data Science Dept.} \\
     \textit{Fraunhofer Institute for Experimental Software Engineering (IESE)}\\
     Kaiserslautern, Germany \\
     \href{https://orcid.org/0000-0002-7696-0046}{0000-0002-7696-0046}
  }
}

\maketitle

\begin{abstract}
Data quality deficits can cause unexpected failures in data-driven software. Existing injection methods often ignore causal dependencies, and causal approaches to analysing, detecting, and generating defects for robustness testing remain emerging. In this paper, we present an extension of the open-source Python library \textit{badgers} and a causal approach for generating data quality deficits such as missingness, imbalance, drift, noise, and outliers. The goal is to support robustness testing through reproducible, causally specified data deficits. We illustrate the potential through a simple structural causal model.
\end{abstract}

\begin{IEEEkeywords}
Software Testing, Causal Graphs, Data Augmentation, Data-driven Software
\end{IEEEkeywords}

\section{Introduction}
Data-driven software is software that relies on machine learning, data mining, or statistical models to make decisions. It is used when classical rule-based programming is no longer practicable. Testing such software is challenging because its expected behaviour can be hard to specify, it may react strongly and non-linearly to small input changes, and it often operates over a large input space \cite{siebert2022construction,martinez2022software}.

Its quality depends on the data used during both development and operation. Development data often provides an incomplete view of the deployment environment. Operational data may contain conditions that were absent or rare during development, such as missing values, drift, class imbalance, noise, or outliers. These differences can reduce system performance and expose unexpected behaviour.

One approach to testing such systems is fault injection: deliberately introducing data quality deficits and observing how the system responds. This requires test data containing relevant and realistic types of faults. However, identifying and modelling such faults is challenging because the data-generating process, including the mechanisms through which faults occur, is often unknown, only partially understood, or difficult to formalise from domain expertise.

Existing approaches have commonly generated deficits without explicitly modelling the data-generating process. They often focus on individual deficit types or specific domains, which may result in modified data with implausible dependencies or unintended biases \cite{chhetri2025realism,sara2026synthetic}. More recently, the field has begun to move towards causal approaches that explicitly represent the data-generating process and model how data quality deficits arise. Such approaches aim not only to generate more realistic faulty data, but also to assess whether a test suite covers relevant fault-generating mechanisms and their effects on system behaviour (test adequacy), and whether target quantities remain recoverable from the information available at operation time.

Existing work provides limited support for generating multiple data quality deficits from an observed dataset and an explicit causal graph. To the best of our knowledge, no domain-agnostic library currently provides this functionality. 
We present an extension of \textit{badgers}\footnote{\url{https://github.com/Fraunhofer-IESE/badgers}}, 
an open-source Python library for generating data quality deficits to test data-driven software. Given a tabular dataset and a causal graph, it produces modified datasets with missingness, drift, class imbalance, noise, or outliers. \textit{Badgers} is designed as a general-purpose library but the current extension using causal graphs focuses first on tabular data. Supporting time-series data would require modelling temporal dependencies in the causal graph. Extending \textit{badgers} to unstructured data would require suitable causal representations and causal generative models, both of which remain active areas of research.

\section{Related Work}\label{sec:related-work}

\subsection{Causal Models for Data Quality Analysis}

Causal models have been used to detect data quality deficits. More specifically the field of anomaly detection and root cause analysis have used causal graphs to identify the root causes of outliers and propose causal outlier scores (see for instance \cite{budhathoki2022causal,nguyen2026causal}). These techniques have been applied in production systems \cite{mehling2023causality,xu2026anomaly}. Further examples of causal root-cause analysis and fault detection more specific to software engineering can be found in \cite{siebert2023application,giamattei2025causal}. In contrast, our approach generates data quality deficits for testing rather than detecting deficits in observed data.

Causal models can also represent the observation and selection processes through which deficits arise. In the case of missing data, causal models distinguish underlying variables, missingness indicators, and observed proxies \cite{mohan2013graphical,mohan2021graphical,shpitser2015missing}. This makes assumptions about missingness mechanisms explicit and supports reasoning about recoverability, that is, whether a target quantity can still be identified from the observed data. A causal taxonomy of drift has been proposed recently in \cite{barboza2026conceptdriftcausalperspective}. 
In principle, such causal analyses can be applied to other data-quality deficits. For example, noise and outliers may arise from the underlying process or from faulty measurement, while imbalance may arise from population characteristics or selection mechanisms. However, to the best of our knowledge, comparable causal formalisms and recoverability analyses have not yet been systematically investigated for these deficit types.

\subsection{Causal Generation and Intervention}

Structural causal models and graphical causal models can be used as generative models. Given a causal graph, a mechanism is specified or estimated for each variable conditional on its parents. For example, in Python, DoWhy-GCM \cite{bloebaum2022dowhygcm} and PyMC \cite{oriol2023pymc} provides such features. Synthetic observations can then be generated by evaluating these mechanisms in causal order. Causal generative approaches, including causal variational autoencoders, GAN and diffusion models, can generate observational, interventional, or counterfactual samples for unstructured data \cite{komanduri2023identifiable,nguyen2026causal}.

Causal synthetic-data generation has been applied in domain-specific settings, for example in manufacturing \cite{hennebold2025synthetic}, recruitment \cite{iommi2025causal}, and clinical-data generation \cite{cheng2026causalsynthgeneratingstructurallysound} to study the impact of interventions. These approaches primarily focus on generating fully synthetic data, without data quality problems.

\subsection{Causal Simulation of Data Quality Deficits}
Generally, existing methods for injecting individual deficits, such as missing values, outliers, noise, class imbalance, or drift, into datasets \cite{steinbuss2021outliers,santos2019missing,chhetri2025realism,sara2026synthetic} are not based on causal models. Such methods 
modify values without explicitly representing dependencies in the data-generating, measurement, or selection processes.

Only recently, causal models have been used to generate data quality deficits by simulating changes in the data-generating process. This is particularly relevant for drift where causal models are used to generate different types of drift and test the robustness of data-driven software (e.g., ML models) \cite{barboza2026cadrifttimedependentcausalgenerator,barboza2026conceptdriftcausalperspective,webb2016characterizing,lafrance2026causalparametricdriftsimulation}.


\subsection{Research Gap and Tooling Opportunities}
Existing work shows that causal models can support data-quality analysis, synthetic-data generation, and the simulation of data deficits. However, two gaps remain.

First, support for generating several data-quality deficits from an existing dataset and a user-supplied causal graph remains limited. To the best of our knowledge, no reusable and domain-agnostic framework currently provides this functionality for tabular data and software testing.

Second, formal criteria for assessing the adequacy of causally generated test data remain underdeveloped. Existing work on missing data provides results on recoverability, that is, whether target quantities can be identified despite missingness under explicit causal assumptions. However, analogous criteria for other deficit types, and for assessing whether generated deficits adequately cover relevant fault mechanisms and their effects on software behaviour, remain limited.

\textit{Badgers} addresses the first gap by supporting the causally guided generation of missingness, noise, outliers, imbalance, and drift from a tabular dataset and a causal graph. Its purpose is to generate test data for assessing the robustness of data-driven software. Although \textit{badgers} does not by itself resolve the second gap, it provides an experimental basis for investigating test adequacy and recoverability under explicit causal assumptions.

\section{Causal Data-Quality Deficit Generation}
\begin{figure}[!t]
    \centering
    \begin{tikzpicture}[
        /utils/exec={\definecolor{cbBlue}{RGB}{0,114,178}
                     \definecolor{cbOrange}{RGB}{230,159,0}},
        observed/.style={
            circle,
            draw=cbBlue,
            fill=cbBlue!20,
            minimum size=6mm,
            inner sep=0pt,
            line width=0.5pt
        },
        dgp/.style={
            circle,
            draw=cbOrange,
            fill=cbOrange!30,
            minimum size=6mm,
            inner sep=0pt,
            line width=1.5pt
        },
        >=stealth,
        scale=0.8
    ]
        \node[dgp] (c) at (0,1.2) {$C$};
        \node[dgp] (x) at (-1,0)  {$X$};
        \node[dgp] (y) at (1,0)   {$Y$};
        \node[observed] (oc) at (-1.5,1.2) {$O_C$};
        \node[observed] (ox) at (-2.5,0)  {$O_X$};
        \node[observed] (oy) at (2.5,0)   {$O_Y$};
        \node[observed] (rc) at (-3,1.2) {$R_C$};
        \node[observed] (rx) at (-4,0)  {$R_X$};
        \node[observed] (ry) at (4,0)   {$R_Y$};
        
        \draw[->,cbOrange,thick] (c) -- (x);
        \draw[->,cbOrange,thick] (c) -- (y);
        \draw[->,cbOrange,thick] (x) -- (y);
        \draw[->,cbBlue] (x) -- (ox);
        \draw[->,cbBlue] (y) -- (oy);
        \draw[->,cbBlue] (c) -- (oc);
        \draw[->,cbBlue] (rx) -- (ox);
        \draw[->,cbBlue] (ry) -- (oy);
        \draw[->,cbBlue] (rc) -- (oc);
    \end{tikzpicture}%
    \caption{Examplary graph. Orange: data-generating process graph $G$. Blue: observation process graph $G^{obs}$.}
    \label{fig:examplary-graph}
\end{figure}
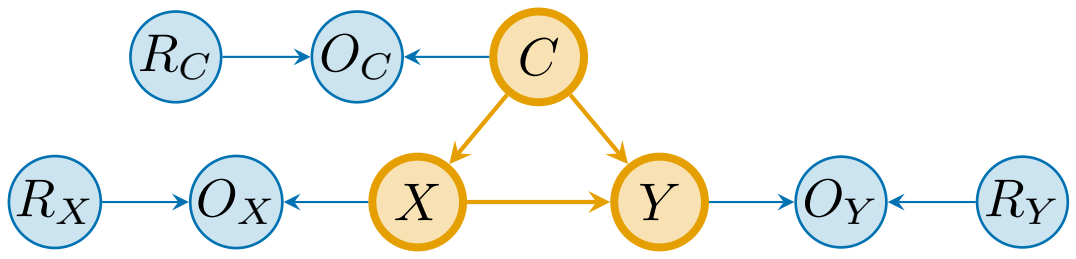
\label{sec:method}
\textit{Badgers} builds on the notion of m-graph (a causal graph explicitly representing the observation process) defined in \cite{mohan2013graphical} and on the classification proposed in \cite{barboza2026conceptdriftcausalperspective}, extending these approaches to other types of data quality deficit.

\subsection{Data-Generating Process}

We represent the data-generating process by a structural causal model (SCM)
$
\mathcal{M} = (U, V, F, P(U)),
$
where $U$ denotes exogenous variables, $V$ endogenous variables, $F$ a set of structural mechanisms, and $P(U)$ a distribution over the exogenous variables. The SCM induces a directed causal graph
$
G = (U \cup V, E),
$
where $E$ is the set of causal edges.

Each endogenous variable $V_i \in V$ is determined by a structural mechanism
$
V_i := f_i(\mathrm{Pa}_G(V_i), U_{V_i}),
$
where $\mathrm{Pa}_G(V_i)$ denotes the parents of $V_i$ in $G$, and $U_{V_i}$ represents exogenous factors affecting $V_i$.

\subsection{Observation Process}

The observed data available to a data-driven software need not directly reflect the underlying variables. Like in \cite{mohan2013graphical}, we distinguish the underlying variables in $V$ from their recorded counterparts in a set of observed variables $O$. The observation process augments the causal graph $G$ with observed variables $O$ and observation-process variables $R$, resulting in an observation graph
$
G^{\mathrm{obs}} = (U \cup V \cup O \cup R, E^{\mathrm{obs}}).
$

For each measurable variable $X \in V$, an observed counterpart $O_i \in O$ is determined by a measurement mechanism
$
O_i := m_i(V, R_i),
$
where $R_i \in R$ represents the state of the observation process. An example of $G$ and $G^{obs}$ is given in Figure \ref{fig:examplary-graph}.

The variables in $R$ describe whether and how underlying values are observed. They can represent missingness, measurement noise, sensor bias or failure, corrupted values, and selection. In our convention, $R_i\in[0,1]$ is interpreted as the probability that a deficit is applied to the observed variable. For example, $R_i=1$ may cause $O_i$ to be missing (as in \cite{mohan2013graphical,shpitser2015missing,mohan2021graphical}), to be noisy or an anomalous measurement. Note that the variables in $R$ may depend on other variables.

\subsection{Causal Origins of Data-Quality Deficits}
Data-quality deficits may originate either in the data-generating process or in the observation process. In the SCM $\mathcal{M}$, interventions such as $do(V_i := v)$ represent genuine events affecting an endogenous variable $V_i$ with their effects propagating to the descendants of $V_i$ in $G$. In the observation graph $G^{\mathrm{obs}}$, interventions on observation-process variables, such as $do(R_i := r)$, affect how a value is recorded.

Deficits may also be systematic changes affecting a population, environment, or time period. These can be represented by modifying exogenous distributions: $P(U) \leftarrow P'(U)$; structural mechanisms: $F \leftarrow F'$; measurement mechanisms: $m_X \leftarrow m'_X$; or even the graph structures $G \leftarrow G'$ or $G^{\mathrm{obs}} \leftarrow G'^{\mathrm{obs}} $.

The same data-quality deficit may result from different causal origins. For example, an outlier may correspond to a genuine extreme event or to a faulty sensor measurement (see examples in Table \ref{tab:deficit-origins}). 

\begin{table}[htbp]
\centering
\setlength{\tabcolsep}{5pt}
\begin{tabular}{|p{0.18\linewidth}|p{0.34\linewidth}|p{0.34\linewidth}|}
\hline
\textbf{Deficit type} &
\textbf{Data-generating process} &
\textbf{Observation process}\\
\hline
Noise &
A disturbance or change in exogenous variability affects the true value of a variable. &
A measurement mechanism adds random error to recorded values. \\
\hline
Outliers &
A genuine rare event or an altered causal relation produces an extreme or contextually unusual value. &
A sensor failure or corrupted measurement produces an anomalous recorded value. \\
\hline
Missingness &
Not applicable here &
A selection mechanism causes a value to be unavailable. \\
\hline
Imbalanced-ness &
Existing unequal class prevalence or unequal density across regions of the input space. &
Selection or recording mechanisms under- or over-represent particular classes or regions. \\
\hline
Drift &
Changes to $P(U)$, $F$, or $G$ alter the data-generating process across time or environments. &
Changes to $m_i$, $R_i$, or $G^{\mathrm{obs}}$ alter the observation process. \\
\hline

\end{tabular}
\caption{Data-quality deficit manifestations and their possible causal origins.}
\label{tab:deficit-origins}
\end{table}

\section{Implementation}
\subsection{Overview}
The design of \textit{badgers} is based on standardised and extensible objects, referred to as \textit{generators}. A generator takes a dataset as input, derives relevant contextual information from it, and generates a specified data-quality deficit. The library follows a simple API: as of version 0.1.0, each generator implements a function $\texttt{generate}:~(X, \ast)~\longmapsto~X_t$, where $X$ is the input data of the variables in $V$ and $X_t$ is the corresponding transformed data. The additional parameters denoted by $\ast$ vary across generators. This design allows generators to be composed into pipelines, in which the transformed output of one generator serves as the input to the next.

To incorporate causal information, \textit{badgers} introduces separate objects for modelling the data-generating and the observation processes. A \texttt{DGP} object represents the SCM $\mathcal{M}$ and supports sampling and interventions using the do-operator. To do so, it relies on Pymc \cite{oriol2023pymc} and DowhyGCM \cite{bloebaum2022dowhygcm} (both act as different backends). The \texttt{DGP} objects are used to help implement deficits that arise in the data-generating process (Table \ref{tab:deficit-origins}, 2\textsuperscript{nd} column). 

A \textit{Selector} object represents the observation process. Its current interface specifies a function $\sigma:~(X, \ast)~\longmapsto~\{R_{i}\}_{V_i \in V}$, which returns observation states for measurable variables. These states are then used by the generators to apply modifications. This is used to help implement deficits that arise in the observation process (Table \ref{tab:deficit-origins}, 3\textsuperscript{rd} column).

To ensure reproducibility, generators can be instantiated with seeded random number generator.
Furthermore, each generator reports which instances were affected by the last generated deficit for traceability and further analysis.

\subsection{Generators Currently Implemented}
\textit{Badgers} is designed to be modality agnostic. Generators are organized by modality (tabular data, time series, text, etc.) and by type of defect (outliers, noise, drift, etc.). 
In this paper we only present generators that use the conceptual framework introduced above, from the module \texttt{badgers.generators.tabular\_data}. 

Drift, noise and outliers generators come in two variants: a \textit{direct} variant that modifies the observed data itself, and a \textit{causal} variant that injects the defect through a \texttt{DGP} object (an intervention on the affected nodes), so that the change propagates to the descendants of the modified nodes through the SCM. Imbalance and missingness have so far no causal counterparts. Below are the currently implemented strategies for the different deficits:
\subsubsection{Drift}
The values of one or more columns are systematically moved away from their original position (mean shift / geometrical translation), per column or per class, with a fixed or randomly drawn shift.

\subsubsection{Imbalance}
Some rows (e.g., of some classes or value ranges) become much rarer: rows are dropped by subsampling, or duplicated by oversampling.

\subsubsection{Missingness}
Values are marked as missing, following the taxonomy of Rubin~\cite{rubin1976inference}: completely at random (MCAR), at random depending on another feature (MAR), or not at random (MNAR, depending on the value itself).

\subsubsection{Noise}
Random values drawn from a user-chosen distribution (e.g., Gaussian) are added to the selected rows.

\subsubsection{Outliers}
Rows with unusual values are appended to the data by out-of-distribution samplers: extreme value sampling, low density sampling, recombining existing instances values. Many of these can be traced back to \cite[\S6]{steinbuss2021outliers}.

\begin{figure*}[!t]
    \centering
    \subfloat[Generators acting directly on the observed variables]{%
        \includegraphics[width=0.5\textwidth]{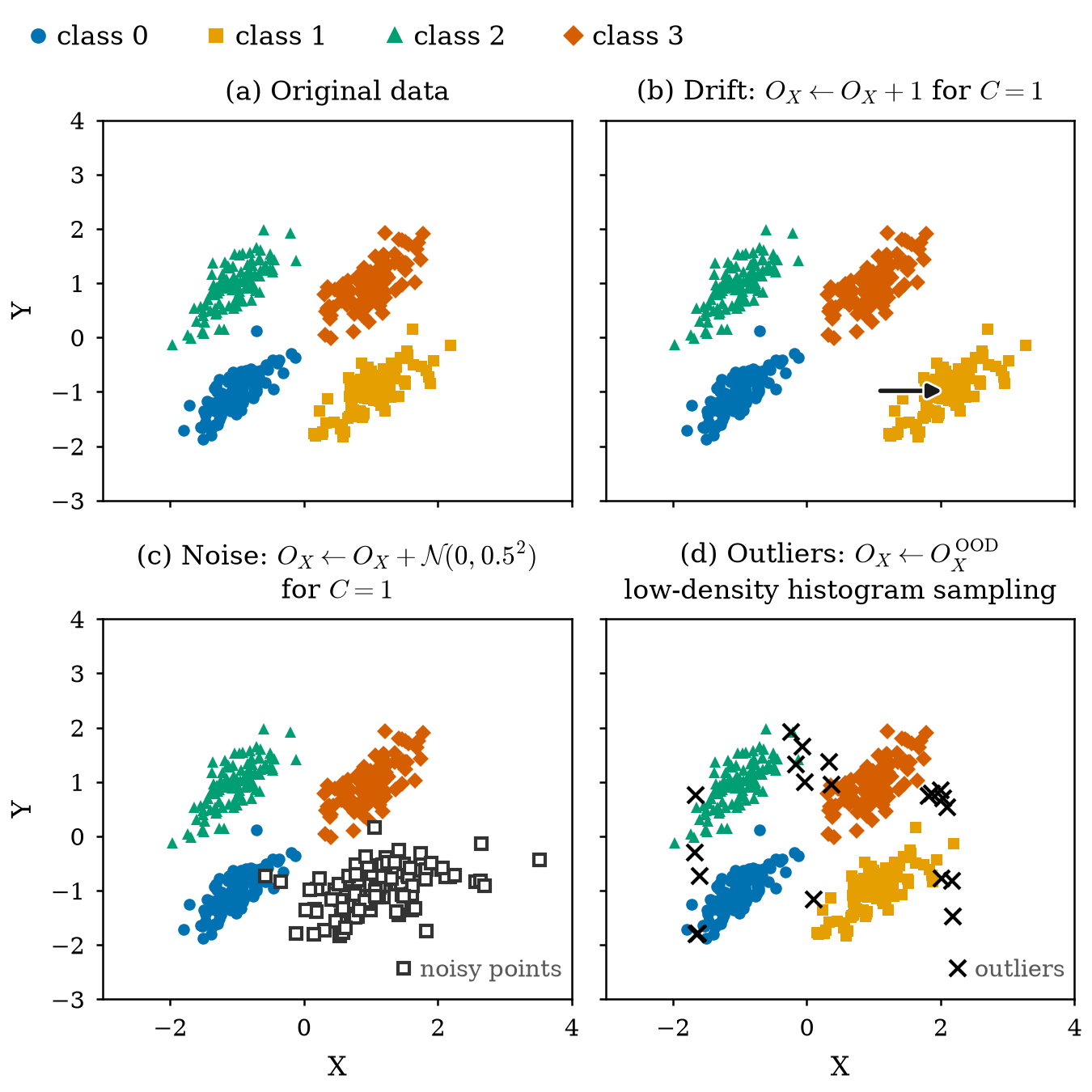}%
        \label{fig:generators-direct}%
    }%
    \hfill 
    \subfloat[Generators acting on the data-generating process]{%
        \includegraphics[width=0.5\textwidth]{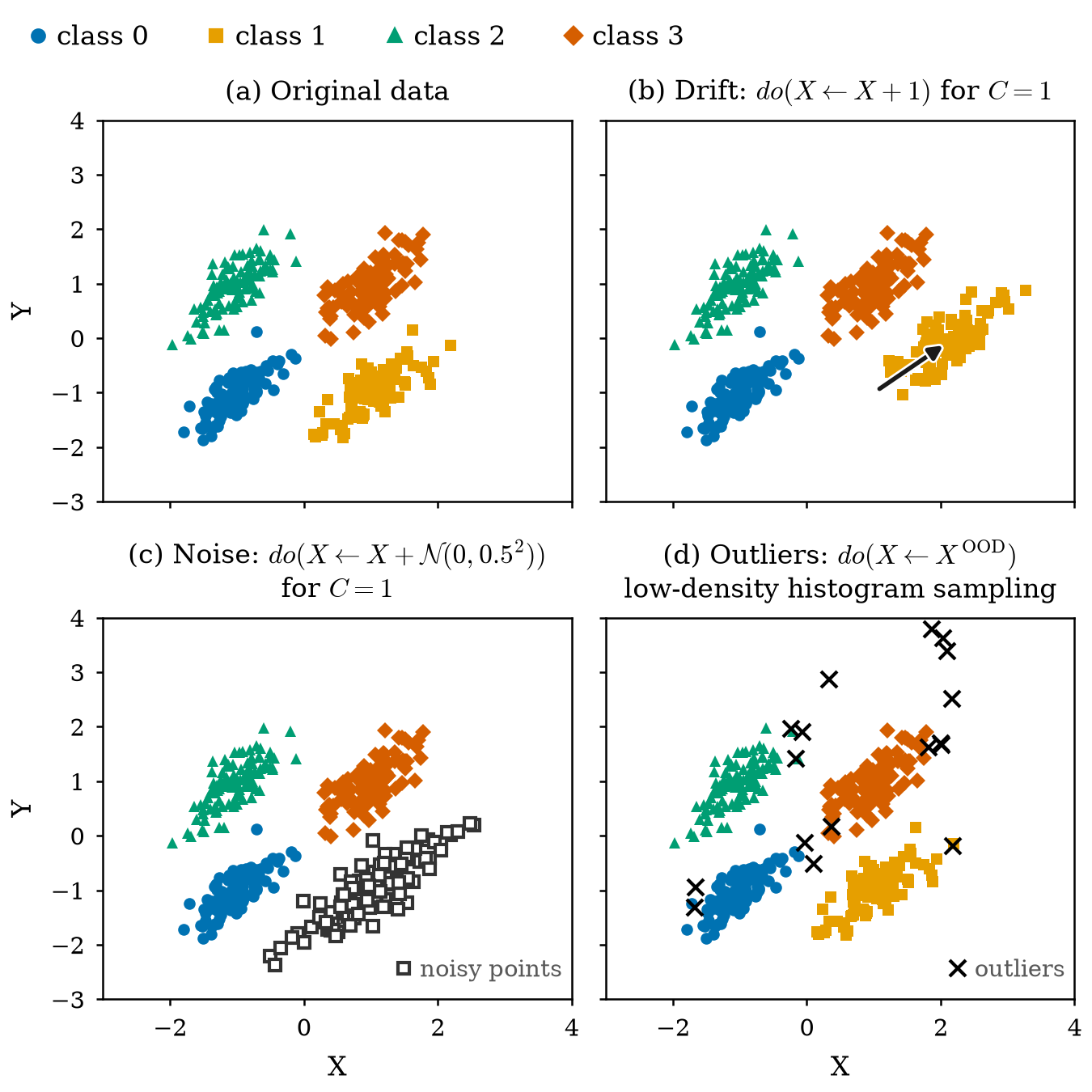}%
        \label{fig:generators-causal}%
    }%
    
    \caption{Application of generators}
    \label{fig:illustration}
\end{figure*}

\section{Illustrative Example}\label{sec:example}
\subsection{Setup}
We illustrate \textit{badgers}' potential using an exemplary SCM corresponding to the graphs in Figure \ref{fig:examplary-graph}:
\[
\left\{
\begin{aligned}
C &\in \{0,1,2,3\} \\
X &= \mu_C + U_X, \quad U_X \sim \mathcal{N}(0,\, 0.145)\\
Y &= \delta_C + 0.724X + U_Y, \quad U_Y \sim \mathcal{N}(0,\, 0.069)
\end{aligned}
\right.
\]

\noindent
with $\mu_C \in \{-1,+1,-1,+1\}$, and $\delta_C \in \{-0.276,-0.276,+0.276,+0.276\}$ for classes $0,1,2,3$. 

\subsection{Effect of deficits}
We apply three deficits: drift, noise and outliers, each with two variants. The direct variant only changes the observed variable $O_X$ (Figure \ref{fig:generators-direct}), while the causal variant changes $X$ in the SCM, propagating the change in $Y$ (Figure \ref{fig:generators-causal}).

We compare the reaction of three predictors (a classifier, a regressor and an outlier detector) to the six scenarios. The classifier predicts $C$ from $(X,Y)$, the regressor predicts $Y$ from $(X,C)$, and the outlier detector predicts outliers based on $(X,Y)$. We used scikit-learn \cite{scikitlearn2011} RandomForestClassifier, RandomForestRegressor and IsolationForest (100 estimators, fixed random seed). Each predictor was trained using clean data (200 instances). For testing, we first generated clean data (200 new instances), applied each deficit separately, and tested the predictors on each transformed dataset. The baseline is tested on the test data before any deficits are applied. For classification, we measure accuracy and the F1 score. For regression, we measured the mean squared error and R$^2$ score\footnote{classification and regression metrics from \href{https://scikit-learn.org/stable/api/sklearn.metrics.html}{sklearn.metrics}: accuracy\_score, f1\_score (with average = "macro"), mean\_squared\_error, and r2\_score.}. Finally, for outlier detection, we simply computed the proportion of rows flagged by IsolationForest (trained with contamination $=0.1$). Each experiment whas run 100 times, each time with a different seed.

\begin{figure}[!t]
    \centering
    \includegraphics[width=\linewidth]{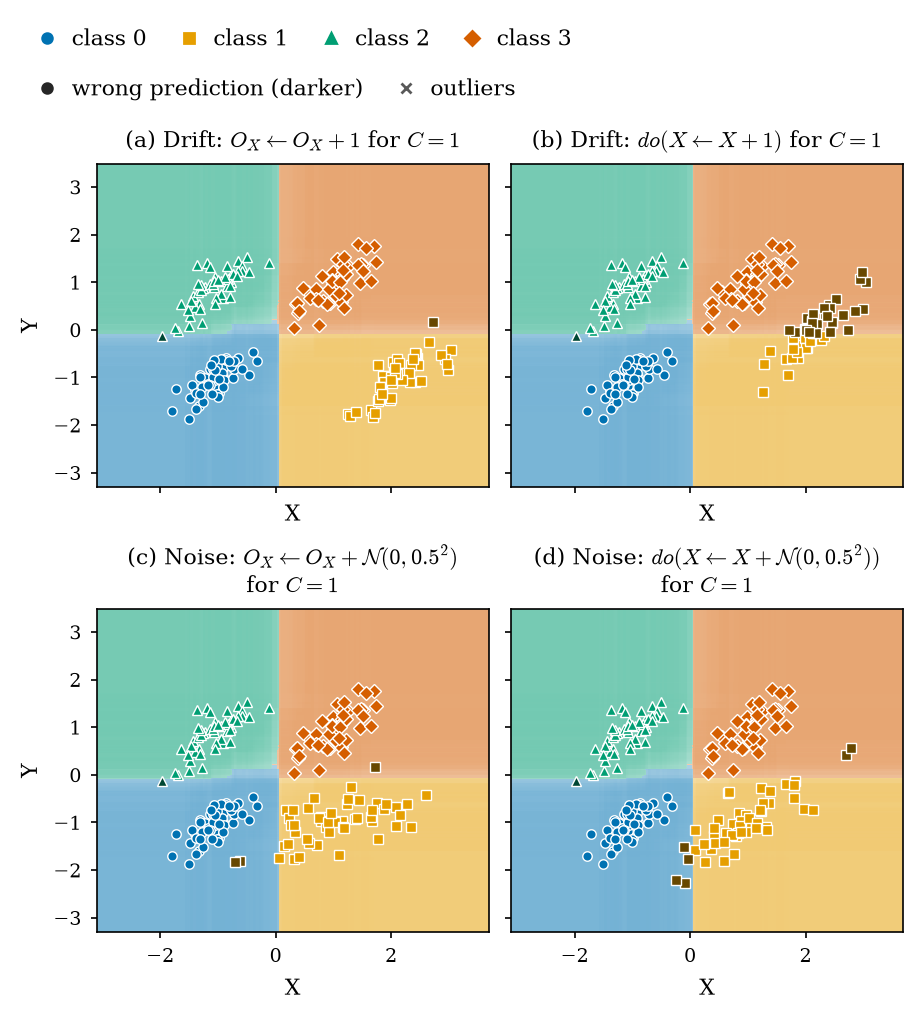}
    \caption{Comparison between the direct and causal strategies. Background colours: decisions boundaries of the classifier. Dark points: wrong classifications.}
    \label{fig:decisions}
\end{figure}

Table \ref{tab:defect-impact} show the differences between the baseline (before applying the deficits) and each deficit. The effect of a deficit depends not only on its type or magnitude, but also on how it changes observations relative to the predictor’s learned decision boundary (see examples in Figure~\ref{fig:decisions}). Deficits that leave observations within the same decision region may have little effect, even when the distribution visibly changes (Figure~\ref{fig:decisions} (a), (c), and (d)). By contrast, deficits that move observations across learned decision boundaries directly change predictions quality (Figure~\ref{fig:decisions} (b)). The full experiments are available in \href{http://dx.doi.org/10.24406/fordatis/492}{the paper replication package}.

\begin{table}[t]
\centering\scriptsize
\setlength{\tabcolsep}{2pt}
\begin{tabular}{|l|c|cc|cc|cc|}
\hline
 & Baseline & \multicolumn{2}{c|}{Drift} & \multicolumn{2}{c|}{Noise} & \multicolumn{2}{c|}{Outliers} \\
 & & Direct & Causal & Direct & Causal & Direct & Causal \\
\hline
\multicolumn{8}{|l|}{\textbf{Classification}} \\
\hline
Acc & 0.99$\mathbin{\scriptscriptstyle\pm}$0.00 & 0.99$\mathbin{\scriptscriptstyle\pm}$0.00 & 0.89$\mathbin{\scriptscriptstyle\pm}$0.04 & 0.98$\mathbin{\scriptscriptstyle\pm}$0.01 & 0.96$\mathbin{\scriptscriptstyle\pm}$0.02 & 0.95$\mathbin{\scriptscriptstyle\pm}$0.01 & 0.95$\mathbin{\scriptscriptstyle\pm}$0.01 \\
F$_1$ & 0.99$\mathbin{\scriptscriptstyle\pm}$0.00 & 0.99$\mathbin{\scriptscriptstyle\pm}$0.00 & 0.89$\mathbin{\scriptscriptstyle\pm}$0.04 & 0.98$\mathbin{\scriptscriptstyle\pm}$0.01 & 0.96$\mathbin{\scriptscriptstyle\pm}$0.02 & 0.95$\mathbin{\scriptscriptstyle\pm}$0.01 & 0.95$\mathbin{\scriptscriptstyle\pm}$0.01 \\
\hline
\multicolumn{8}{|l|}{\textbf{Regression}} \\
\hline
MSE & 0.11$\mathbin{\scriptscriptstyle\pm}$0.01 & 0.19$\mathbin{\scriptscriptstyle\pm}$0.03 & 0.19$\mathbin{\scriptscriptstyle\pm}$0.05 & 0.14$\mathbin{\scriptscriptstyle\pm}$0.01 & 0.14$\mathbin{\scriptscriptstyle\pm}$0.01 & 0.13$\mathbin{\scriptscriptstyle\pm}$0.01 & 0.20$\mathbin{\scriptscriptstyle\pm}$0.04 \\
R$^2$ & 0.90$\mathbin{\scriptscriptstyle\pm}$0.01 & 0.83$\mathbin{\scriptscriptstyle\pm}$0.03 & 0.77$\mathbin{\scriptscriptstyle\pm}$0.06 & 0.87$\mathbin{\scriptscriptstyle\pm}$0.01 & 0.88$\mathbin{\scriptscriptstyle\pm}$0.01 & 0.88$\mathbin{\scriptscriptstyle\pm}$0.01 & 0.85$\mathbin{\scriptscriptstyle\pm}$0.03 \\
\hline
\multicolumn{8}{|l|}{\textbf{Outlier Detection}} \\
\hline
F.\% & 12.4$\mathbin{\scriptscriptstyle\pm}$3.4 & 32.5$\mathbin{\scriptscriptstyle\pm}$3.0 & 30.1$\mathbin{\scriptscriptstyle\pm}$3.5 & 15.2$\mathbin{\scriptscriptstyle\pm}$3.9 & 17.4$\mathbin{\scriptscriptstyle\pm}$3.9 & 15.5$\mathbin{\scriptscriptstyle\pm}$4.2 & 17.9$\mathbin{\scriptscriptstyle\pm}$4.0 \\
\hline
\end{tabular}
\caption{Impact of the deficits on predictors (means and standard-deviations over 100 runs). Acc: accuracy, F$_1$: macro-F1 score, MSE: mean squared error, R$^2$: coefficient of determination,
F\%: share of rows flagged as outliers.
}
\label{tab:defect-impact}
\end{table}

\section{Conclusion}
We presented a causal extension of \textit{badgers} for generating data quality deficits in tabular data. The approach distinguishes deficits propagating through the data-generating process from those introduced in the observation process.

Our simple illustration already showed that direct and causal variants of the same deficit can produce different effects on data-driven software. However, the current illustration is very simplistic and limited to a synthetic SCM. Future work, beyond the development of the library itself, should explore the approach on real systems, develop theoretical work on data-quality deficits, and develop adequacy measures for causal fault mechanisms.

\textit{Badgers} contributes to the growing research on causal methods for software engineering \cite{rodriguezcardenas2026rethinkingsoftwareempiricalstudies,pietrantuono2026vision} by supporting both their investigation and practical application, with the aim of bridging foundational work on data-quality deficits, like missingness \cite{mohan2013graphical} and drift \cite{barboza2026conceptdriftcausalperspective}, and executable testing practice.

\bibliographystyle{ieeetr}
\bibliography{main}

\end{document}